\documentclass[11pt,a4paper]{article}

\usepackage{amssymb,amsmath,amsthm,mathtools,bm}

\usepackage{graphicx,xcolor,booktabs,array}
\usepackage{caption}
\newcommand{\tabnote}[1]{%
    \par\vspace{2mm}\begin{minipage}{0.97\linewidth}
    \footnotesize\raggedright #1\end{minipage}%
}

\usepackage[T1]{fontenc}
\usepackage[utf8]{inputenc}
\usepackage{lmodern}
\usepackage[margin=24mm,headheight=15pt]{geometry}
\usepackage{enumitem,microtype,placeins}
\usepackage[round,authoryear]{natbib}
\usepackage[colorlinks=true,linkcolor=blue!40!black,citecolor=blue!40!black,urlcolor=blue!40!black]{hyperref}
\numberwithin{equation}{section}
\numberwithin{table}{section}
\numberwithin{figure}{section}

\DeclareMathOperator{\Var}{Var}
\theoremstyle{plain}
\newtheorem{proposition}{Proposition}
\newtheorem{theorem}{Theorem}

\newcommand{\T}{\top}
\newcommand{\bx}{\bm{x}}
\newcommand{\by}{\bm{y}}
\newcommand{\bz}{\bm{z}}
\newcommand{\bh}{\bm{h}}
\newcommand{\bt}{\bm{t}}
\newcommand{\bd}{\bm{d}}
\newcommand{\bv}{\bm{v}}
\newcommand{\bw}{\bm{w}}
\newcommand{\bq}{\bm{q}}

\newcommand{\bs}{\bm{s}}
\newcommand{\ba}{\bm{a}}
\newcommand{\bH}{\bm{H}}
\newcommand{\bD}{\bm{D}}
\newcommand{\bG}{\bm{G}}

\newcommand{\bS}{\bm{S}}
\newcommand{\bV}{\bm{V}}
\newcommand{\bbeta}{\bm{\beta}}
\newcommand{\btheta}{\bm{\theta}}
\newcommand{\bkappa}{\bm{\kappa}}
\newcommand{\bpsi}{\bm{\psi}}
\newcommand{\bmu}{\bm{\mu}}
\newcommand{\E}{\mathcal E}
\newcommand{\Op}{O_p}
\newcommand{\MC}{\mathrm{MC}_{x}}
\newenvironment{keywords}{\par\noindent\textbf{Key Words:} }{\par\medskip}

\hypersetup{pdftitle={Stabilizing model calibration for domain estimation with incomplete auxiliary information},pdfauthor={Andrius Čiginas and Donatas Šlevinskas}}

\begin{document}
\title{\textbf{Stabilizing model calibration for domain estimation\\
with incomplete auxiliary information}}
\author{
Andrius~Čiginas\thanks{Corresponding author. E-mail:
\texttt{andrius.ciginas@mif.vu.lt}.} \qquad
Donatas~Šlevinskas\\[0.4em]
{\small Vilnius University, Faculty of Mathematics and Informatics,}\\
{\small Institute of Data Science and Digital Technologies}\\
{\small Akademijos str.~4, LT-08412 Vilnius, Lithuania}
}
\date{}
\maketitle

\begin{abstract}
Auxiliary sources can improve estimates of domain totals from probability surveys, but incomplete population coverage and limited overlap can lead model calibration to produce unacceptable weights. We study a partial-calibration procedure that preserves equations for known auxiliary totals while relaxing the constraint on a total of fitted proxy values. A working prediction function is estimated on the linked overlap between the survey and the auxiliary source. Along the resulting calibration path, the procedure selects the largest proxy contribution satisfying prescribed weight and stability conditions. If no candidate is accepted, it uses a regression estimate based on the probability sample and fully observed auxiliary variables. We derive a uniform design-error rate allowing data-dependent selection and establish consistency of a bootstrap variance estimator under additional regularity conditions. The main simulation shows lower average relative mean squared error than exact calibration with the same acceptance conditions, while bounded exact calibration remains a strong comparator. Applications to enterprise surveys show gains in estimated precision for turnover and job vacancies, with mixed results for investment. The findings describe when selective relaxation can retain useful auxiliary information without requiring exact agreement with its fitted total.
\end{abstract}


\section{Introduction}\label{sec:introduction}

Administrative records, cut-off collections and online sources can provide useful auxiliary information for probability surveys. Such sources often contain a proxy closely related to the study variable while covering only part of the population. This information is particularly valuable for domain estimation, where the probability sample may contain few observations. However, exact calibration to the proxy can produce unacceptable weights. Difficulties arise when few sampled units are linked to the source, when the fitted predictions are largely explained by variables already used in calibration, or when matching the fitted total requires weights that are large relative to the original design weights.

Calibration adjusts probability-sample weights to reproduce known auxiliary totals \citep{ds}. The probability sample also provides the basis for design-based inference using a supplementary source \citep{wu2022}. \citet{kt} use source-membership indicators and totals from an incomplete source as calibration information. Model calibration (MC) incorporates fitted auxiliary values and their totals into survey estimation \citep{ws}. In the incomplete-source setting, \citet{sbc} estimate a working prediction function on the linked overlap between the probability sample and the auxiliary source. Their domain-specific calibration equations match the population counts of units inside and outside the source and the total of the fitted predictions over the source. The realized source is held fixed under repeated probability sampling, so its selection mechanism need not be modeled. When calibration cannot be used, their procedure returns a direct estimate; the resulting domain estimates can subsequently enter a Fay--Herriot model. Here, we develop the calibration step to retain useful proxy information when exact matching yields unacceptable weights.

We include the known totals of fully observed auxiliary variables as explicit calibration constraints, alongside the two population-count constraints. The calibration equations of \citet{sbc} contain only the counts and fitted proxy total. Although their baseline weights may come from generalized regression (GREG), a subsequent calibration to those three constraints need not preserve the original auxiliary-total equation. In the present construction, the count and auxiliary-total constraints remain exact along a one-dimensional calibration path, while the proxy-total constraint can be relaxed. The maximum admissible (MAX) procedure selects the largest proxy contribution satisfying the prescribed acceptance conditions. If no candidate is accepted, it uses a GREG estimate based on the fully observed auxiliary variables. Matched comparisons separate the effects of adding the known auxiliary-total equation, applying common acceptance conditions and relaxing the proxy constraint.

This construction builds on established calibration methods. \citet{rs} adapt calibration tolerances to meet weight bounds while retaining selected equations exactly; \citet{bb} choose the least ridge relaxation compatible with weight restrictions. \citet{gt} develop partial penalization, its endpoint relations and residual linearization. \citet{mr} penalize calibration on fitted values while retaining auxiliary-variable constraints. Recent approaches also balance calibration discrepancies against changes in the weights \citep{longford} or combine exact and approximate calibration under mixed-effects models \citep{gyk}. Range-restricted calibration has related precedents \citep{csw}. The scalar path used here is a specialization of this literature. Repeating parameter selection within a bootstrap sample also has a precedent in \citet{bb}. Our contribution concerns the complete domain procedure with a proxy learned from the same probability sample, incomplete source coverage, explicit acceptance conditions and a direct estimate available when calibration is rejected.

We derive a uniform design-error rate over the calibration path without requiring the selected grid value to converge. We also give sufficient conditions for consistency of a variance estimator based on the Rao--Wu--Yue (RWY) bootstrap \citep{rw,rwy}, with the finite-population correction (FPC) incorporated in the replicate weights \citep{cp}. The variance result requires additional conditions on prediction fitting and calibration decisions.

The empirical study compares matched versions of exact calibration, MAX and bounded exact calibration, assessing mean squared error (MSE) and uncertainty estimation separately. In the main simulation, MAX reduces average relative MSE compared with exact calibration under the same acceptance conditions. We also revisit the turnover, investment and vacancy applications of \citet{sbc}. MAX often has smaller estimated standard errors than GREG in the turnover and vacancy applications, while investment results are mixed. The applications describe estimated precision under the sampling design.

\section{Partial model calibration}\label{sec:method}

\subsection{Population, samples, and prediction model}\label{sec:population}

Let $U=\{1,\ldots,N\}$ denote a finite population partitioned into $M$
nonoverlapping domains $U_1,\ldots,U_M$, where $N_m=|U_m|$.
A probability sample $A\subset U$ of size $n$ is drawn with first-order
inclusion probabilities $\pi_i>0$ and design weights $d_i=1/\pi_i$.
For domain $m$, write $A_m=A\cap U_m$ and $n_m=|A_m|$. The study
variable $y_i$ is observed for $i\in A$, and the aim is to estimate
\begin{equation*}
    t_m=\sum_{i\in U_m}y_i,\qquad m=1,\ldots,M.
\end{equation*}

The auxiliary variables $\bx_i=(1,\widetilde{\bx}_i^\T)^\T$ are observed
throughout $U$, and their domain totals
$\bt_{x,m}=\sum_{i\in U_m}\bx_i$ are known.
A supplementary source covers a subset $B\subset U$ and provides a
proxy measurement $y_i^\star$ of the study variable for $i\in B$.
The records in $A$ and $B$ can be linked.
Define $B_m=B\cap U_m$, $N_{B_m}=|B_m|$, and
$\delta_i=1(i\in B)$. The population and the realized source $B$ are
held fixed in the design-based arguments.

Following \citet{sbc}, we represent the relationship on $B$ by the
working model
\begin{equation}\label{eq:working_model}
    y_i=g(y_i^\star,\bx_i)+\varepsilon_i,\qquad i\in B.
\end{equation}
The function $g$ describes how the proxy and the fully observed
auxiliary variables predict $y$. It may be linear, nonlinear, or
nonparametric. Its fitted version $\hat g$ is obtained from the linked
observations in $A\cap B$, pooling domains when the model is shared.
For a finite-dimensional model $g(\cdot;\btheta)$, this can be done
through a design-weighted estimating equation,
\begin{equation*}
    \sum_{i\in A\cap B}d_i\,
    \bpsi(y_i,y_i^\star,\bx_i;\hat{\btheta})=\bm 0.
\end{equation*}
The particular fits used in the experiments and applications are
specified in Sections~\ref{sec:simulation} and \ref{sec:applications}.
Their fitted values $\hat y_i=\hat g(y_i^\star,\bx_i)$ are computed for
every $i\in B$.

We preserve calibration to the numbers of units inside and outside
$B_m$, together with the fully observed auxiliary totals. The associated
vector and total are
\begin{equation*}
    \bh_i=(1-\delta_i,\delta_i,\widetilde{\bx}_i^\T)^\T,\qquad
    \bt_{h,m}=\sum_{i\in U_m}\bh_i
       =(N_m-N_{B_m},N_{B_m},\bt_{\widetilde x,m}^\T)^\T.
\end{equation*}
Here $\bt_{\widetilde x,m}=\sum_{i\in U_m}\widetilde{\bx}_i$.
The additional fitted calibration variable and its benchmark are
\begin{equation*}
    v_i=\begin{cases}
        \hat y_i,&i\in B,\\
        0,&i\in U\setminus B,
    \end{cases}
    \qquad t_{v,m}=\sum_{i\in B_m}\hat y_i.
\end{equation*}
The same fitted function supplies both the sample values $v_i$ and
the benchmark $t_{v,m}$. Both are therefore random under repeated
selection of $A$, even though $B$ is fixed.

We also define the direct estimator used when the proposed calibration
cannot be applied. Let
\begin{align}
    \hat t_m^{\mathrm{HT}}
        &=\sum_{i\in A_m}d_i y_i,\nonumber\\
    \hat{\bbeta}_{x,m}
        &=\left(\sum_{i\in A_m}d_i\bx_i\bx_i^\T\right)^{-1}
          \sum_{i\in A_m}d_i\bx_i y_i,\nonumber\\
    \hat t_m^{\mathrm{GREG}}
        &=\hat t_m^{\mathrm{HT}}+
          \left(\bt_{x,m}-\sum_{i\in A_m}d_i\bx_i\right)^\T
          \hat{\bbeta}_{x,m}.\label{eq:greg}
\end{align}
These are the Horvitz--Thompson (HT) and GREG estimators.
We use $\hat t_m^F=\hat t_m^{\mathrm{GREG}}$ when $n_m>2$
and the regression system has a finite, full-rank solution; otherwise
$\hat t_m^F=\hat t_m^{\mathrm{HT}}$.
All comparisons use this same rule.

\subsection{The calibration path}

Fix a domain $m$ and suppress its subscript on the sample vectors and
matrices. Write
$\bH=(\bh_i^\T)_{i\in A_m}$,
$\bD=\operatorname{diag}(d_i:i\in A_m)$,
$\bd=(d_i)_{i\in A_m}$, $\by=(y_i)_{i\in A_m}$,
$\bv=(v_i)_{i\in A_m}$, and $\bG=\bH^\T\bD\bH$.
The quadratic calibration distance is
\begin{equation*}
    \Phi(\bw)=\sum_{i\in A_m}\frac{(w_i-d_i)^2}{d_i}.
\end{equation*}
If $\bG$ is nonsingular, define
\begin{align}
    \bw_0&=\bd+\bD\bH\bG^{-1}(\bt_{h,m}-\bH^\T\bd),
       &\hat t_{m,0}&=\bw_0^\T\by,\label{hard}\\
    \hat{\bkappa}&=\bG^{-1}\bH^\T\bD\bv,
       &\bq&=\bv-\bH\hat{\bkappa},\nonumber\\
    C&=\bq^\T\bD\bq,
       &a&=t_{v,m}-\bv^\T\bw_0.\label{residual}
\end{align}
Here $\bw_0$ calibrates only to $\bt_{h,m}$, $\bq$ is the part of the
fitted variable not explained by the columns of $\bH$, and $a$ is
the fitted-total discrepancy remaining after this calibration.
For $C>0$, consider
\begin{equation}\label{path}
    \bw_\alpha=\bw_0+\alpha\bD\bq\,a/C,\qquad
    \hat t_{m,\alpha}=\bw_\alpha^\T\by,\qquad 0\leq\alpha\leq1.
\end{equation}

\begin{proposition}[A partial-calibration identity]\label{prop:path}
Suppose $\bG=\bH^\T\bD\bH$ is nonsingular and
$C=\bq^\T\bD\bq>0$. For each realized sample and fitted predictor,
\begin{align}
    \bw_\alpha&=(1-\alpha)\bw_0+\alpha\bw_1,
       &\bH^\T\bw_\alpha&=\bt_{h,m},\label{affine}\\
    t_{v,m}-\bv^\T\bw_\alpha&=(1-\alpha)a,
       &\hat t_{m,\alpha}&=\hat t_{m,0}
          +\alpha a\hat\beta_q,\qquad
          \hat\beta_q=\frac{\bq^\T\bD\by}{C}.\label{identity}
\end{align}
The vector $\bw_1$ minimizes $\Phi$ subject to calibration to
$(\bt_{h,m}^\T,t_{v,m})^\T$ on $(\bH,\bv)$; $\bw_0$ minimizes
$\Phi$ subject to $\bH^\T\bw=\bt_{h,m}$.
\end{proposition}

The partial-calibration relations in \eqref{affine} and \eqref{identity}
are scalar specializations of the partial-penalization results of
\citet[Subsection 2.1]{bb} and
\citet[equation (12), Results 1--3 and 6]{gt}.
Appendix~\ref{app:proofs} gives a direct proof.
For $0<\alpha<1$, the vector $\bw_\alpha$ in \eqref{path} also minimizes
$\Phi(\bw)+\tau(\bv^\T\bw-t_{v,m})^2$ subject to the hard equations,
where $\tau=\alpha/\{(1-\alpha)C\}$.
The endpoint $\hat t_{m,0}$ uses the two source-coverage counts in
addition to $\widetilde{\bx}$, whereas the direct estimator
\eqref{eq:greg} calibrates only to $\bx$.

\subsection{Selecting the largest acceptable contribution}\label{sec:selection}

The MAX procedure examines the grid $\mathcal A=\{0,0.05,\ldots,1\}$
and selects its largest acceptable value. Its acceptance conditions
address sample support, numerical solvability, and the resulting
weights and estimated total. These checks apply to different fitted
predictors and auxiliary sources. We use the same thresholds in all
simulations and applications below, where $\widetilde{\bx}_i$ contains
one variable and the study totals are positive.

The following prerequisites determine whether the calibration path
can be considered.
\begin{enumerate}[label=(\roman*),leftmargin=*,topsep=3pt,itemsep=3pt]
    \item \emph{Representation of both parts of the domain.}
    The sample contains at least five units in $A_m\cap B_m$ and two
    in $A_m\setminus B_m$.

    \item \emph{Finite and varying fitted values.}
    The predictions are finite on $B_m$. To assess their variation,
    define the weighted overlap mean and standard deviation
    \begin{equation*}
        \bar y_{B,m}=
          \frac{\sum_{i\in A_m\cap B_m}d_i\hat y_i}
               {\sum_{i\in A_m\cap B_m}d_i},\qquad
        s_{B,m}^2=
          \frac{\sum_{i\in A_m\cap B_m}d_i(\hat y_i-\bar y_{B,m})^2}
               {\sum_{i\in A_m\cap B_m}d_i}.
    \end{equation*}
    We require a finite mean and a finite $s_{B,m}>0$. The standardized values
    $(\hat y_i-\bar y_{B,m})/s_{B,m}$ on the overlap must include
    at least two numerically distinct values.

    \item \emph{A solvable hard-calibration system.}
    Before solving the equations, the count columns of $\bH$ are
    divided by their weighted Euclidean norms. The auxiliary column
    is centered at its weighted sample mean and scaled to unit
    weighted norm. Let $\widetilde{\bH}$ denote the resulting matrix.
    Its weighted Gram matrix must have condition number at most
    $10^{10}$, and the smallest singular value of
    $\bD^{1/2}\widetilde{\bH}$ must exceed $10^{-10}$ times the largest.
    The solution $\bw_0$ must be finite and satisfy the numerical
    balance condition in item~\ref{item:balance} of the candidate checks below.
\end{enumerate}

For positive $\alpha$, we also require a numerically usable additional
calibration direction. The standardized fitted variable is
$\tilde v_i=(v_i-\bar y_{B,m}\delta_i)/s_{B,m}$, with its benchmark
computed using the same transformation on $B_m$.
Let $\widetilde{\bq}$, $\widetilde C$, and $\tilde a$ be the quantities
in \eqref{residual} obtained from this variable. We require a finite ratio
\begin{equation*}
    \frac{\widetilde C}
         {\sum_{i\in A_m}d_i\tilde v_i^2}>10^{-20}
\end{equation*}
and finite values of both the weight adjustment
$\bD\widetilde{\bq}\tilde a/\widetilde C$ and the endpoint $\bw_1$.
If this ratio is nonfinite or at most $10^{-20}$, or either vector
above has a nonfinite entry, the method can still consider
$\alpha=0$, using $\bw_0$ directly.
The prerequisites (i)--(iii) continue to apply in that case.

Each candidate $\bw_\alpha$ is checked as follows.
\begin{enumerate}[label=(\alph*),leftmargin=*,topsep=3pt,itemsep=3pt]
    \item\label{item:weightchecks} Every weight is finite and positive, and
    $w_{\alpha i}/d_i\leq25$ for all $i\in A_m$.

    \item The estimated total
    $\hat t_{m,\alpha}=\sum_{i\in A_m}w_{\alpha i}y_i$
    is finite and exceeds $10^{-8}$. This threshold implements the
    requirement of a positive total for the study variables in the
    simulations and applications.

    \item\label{item:balance} Calibration discrepancies must be at most
    $10^{-7}$ times the larger of one and the absolute prescribed total.
    We check the original and numerically rescaled hard equations.
    At $\alpha=1$, we also check the fitted-total equation and its
    equivalent residualized and normalized form.
\end{enumerate}

Let $\mathcal A_{\mathrm{acc},m}$ be the set of grid points meeting
these conditions. The proposed estimator is
\begin{equation}\label{eq:max}
    \hat t_m^{\mathrm{MAX}}=
    \begin{cases}
        \hat t_{m,\hat\alpha_m},\quad
        \hat\alpha_m=\max\mathcal A_{\mathrm{acc},m},
            &\mathcal A_{\mathrm{acc},m}\ne\varnothing,\\
        \hat t_m^F,&\mathcal A_{\mathrm{acc},m}=\varnothing.
    \end{cases}
\end{equation}
The largest accepted $\alpha$ is preferred because, by
\eqref{identity}, it minimizes the absolute remaining fitted-total
discrepancy $(1-\alpha)|a|$ among the acceptable grid points.
It therefore retains the greatest contribution of the fitted
auxiliary total permitted by the chosen restrictions.
This criterion concerns calibration agreement; it is not an
optimization of mean squared error.
The grid is evaluated in descending order, stopping at the first
accepted point.

When calibration is rejected, we use the direct estimator
$\hat t_m^F$ defined in Section~\ref{sec:population}, with its
specified choice between GREG and HT. The positivity and upper-bound
requirements in item~\ref{item:weightchecks} apply to calibration weights;
they are not imposed on the weights of this direct estimator. For a domain observed in full,
we use its known total without evaluating calibration candidates
for that domain.

\subsection{Matched exact and bounded comparators}

We denote by $\MC$ the exact model-calibration procedure with the
same predictor, hard equations, and acceptance criteria as MAX.
It uses $\hat t_{m,1}$ when that endpoint is accepted and the same
direct estimator $\hat t_m^F$ as MAX otherwise. MAX and $\MC$ therefore agree
whenever the exact endpoint is accepted.

The BOUNDED comparator minimizes $\Phi(\bw)$ subject to all hard
and fitted-total equations and the bounds
$10^{-6}\leq w_i/d_i\leq25$. It searches for exact calibration
weights throughout this constrained set, including solutions outside
the one-dimensional MAX path. A relaxed MAX point may also remain
acceptable when the exact bounded problem is infeasible.
BOUNDED applies prerequisites (i)--(iii) of Section~\ref{sec:selection},
the additional conditions stated there for positive $\alpha$, and
candidate checks (b)--(c). Its box constraints replace weight check (a).
It uses $\hat t_m^F$ when these conditions or the bounded problem fail.
Its lower bound is $w_i/d_i\geq10^{-6}$, whereas MAX requires
only $w_i>0$ in item~\ref{item:weightchecks} of Section~\ref{sec:selection}.

The principal comparison between MAX and $\MC$ holds the other
components of the estimation procedure fixed and identifies the
effect of relaxing the fitted-total equation.
Section~\ref{sec:simulation} includes further comparisons to
separate the inclusion of the fully observed auxiliary total from
the weight restrictions. Every comparison retains the estimates
produced by $\hat t_m^F$ when calibration is rejected.

\section{Design consistency with a fitted predictor}\label{sec:rate}

We consider a sequence of finite populations and a fixed domain $m$,
with the dimension of the hard-calibration vector held fixed.
For an array $z=(z_i:i\in U_m)$, which may depend on the fitted model, let
\begin{equation*}
    \E_m(z)=N_m^{-1}
       \left(\sum_{i\in A_m}d_i z_i-\sum_{i\in U_m}z_i\right),
    \qquad \overline{\bG}=\bG/N_m,\qquad r_N\longrightarrow0.
\end{equation*}
The same notation applies componentwise to a vector-valued array.
Typically $r_N=n_m^{-1/2}$ when the domain sample size is deterministic
and tends to infinity.

A common nonzero rescaling of the fitted variable and its benchmark
leaves the calibration path unchanged: $\bq$, $a$, and $C$ scale by
$c$, $c$, and $c^2$, respectively. Thus the assumptions below can be
imposed on a normalized fitted variable $f$, where $v_i=cf_i$ and
$t_{v,m}=c\sum_{i\in U_m}f_i$. The common scale $c\ne0$ may be random.
Write $\bq_f,C_f,a_f$ for the corresponding quantities in
\eqref{residual} computed from $f$.

\begin{theorem}[Uniform rate for a shared fitted predictor]\label{thm:uniform}
Suppose the following design conditions hold on events with probability
tending to one:
\begin{enumerate}[label=(U\arabic*),leftmargin=*,labelsep=0.6em,topsep=3pt,itemsep=3pt]
    \item $\E_m(y)=\Op(r_N)$, $\|\E_m(\bh)\|=\Op(r_N)$, and
    $\E_m(f)=\Op(r_N)$ for the selected fitted variable.
    \item $\overline{\bG}$ is nonsingular,
    $\|\overline{\bG}\|+\|\overline{\bG}^{-1}\|=\Op(1)$, and
    \begin{equation*}
        N_m^{-1}\sum_{i\in A_m}d_i y_i^2=\Op(1),\qquad
        N_m^{-1}\sum_{i\in A_m}d_i f_i^2=\Op(1).
    \end{equation*}
    \item $C_f>0$ and $(C_f/N_m)^{-1}=\Op(1)$.
\end{enumerate}
Then, on the well-defined calibration path,
\begin{equation}\label{uniform}
    \sup_{0\leq\alpha\leq1}
    \frac{|\hat t_{m,\alpha}-t_m|}{N_m}=\Op(r_N).
\end{equation}
If $(\hat t_m^F-t_m)/N_m=\Op(r_N)$, every measurable rule selecting
a valid path point or this direct estimator has the same rate.
In particular, MAX has this rate. The separately defined endpoint
$\hat t_{m,0}$ has this rate under the conditions on $\bh$ and $y$ in (U1)--(U2).
The selection rule may depend on the same sample used to fit the
predictor, without requiring $\hat\alpha_m$ to converge.
\end{theorem}

The proof of Theorem~\ref{thm:uniform} is given in
Appendix~\ref{app:proofs}.

Nonlinear predictors require corresponding arguments for (U1)--(U3).
A smooth finite-dimensional fit can be treated by a local Taylor
expansion, with assumptions on its estimation rate and derivatives.
The five-neighbor predictor in the vacancy application of
Section~\ref{sec:applications} requires a separate argument.

The result establishes a design-error rate and design consistency.
Inference and mean squared error comparisons require additional
conditions. The finite domain sample sizes used in the experiments
assess performance at those sizes; domainwise consistency concerns
increasing information within the domain.

\section{Variance estimation}\label{sec:variance}

\subsection{Bootstrap procedure}

We estimate the design variance of the domain estimator
\eqref{eq:max}, including variation from fitting the prediction model,
selecting $\alpha$, and using the direct estimator when calibration
is rejected. The finite population and the auxiliary source are
held fixed. We use the RWY replicate-weight bootstrap \citep{rw,rwy},
with the FPC incorporated in its weights \citep[Subsection 4.1]{cp}.

Assume stratified simple random sampling without replacement
(SRSWOR). Let $U^{(s)}$, $s\in\mathcal S$, be the sampling strata,
$A^{(s)}=A\cap U^{(s)}$, $N_s=|U^{(s)}|$, $n_s=|A^{(s)}|$,
and $f_s=n_s/N_s$. Thus $d_i=N_s/n_s$ for $i\in A^{(s)}$.
In each noncensus stratum, assume $n_s\geq2$. For replicate $r$,
draw $n_s-1$ times with replacement from $A^{(s)}$, independently
across strata and replicates. If $M_{si}^{*(r)}$ is the multiplicity
of sampled unit $i$, define
\begin{equation}\label{eq:rwy_weights}
    d_i^{*(r)}
    =d_i\left[1+\sqrt{1-f_s}
      \left\{\frac{n_s}{n_s-1}M_{si}^{*(r)}-1\right\}\right].
\end{equation}
Census weights remain one. For $0<f_s<1$, every sampled unit has a
positive replicate weight, including units with zero multiplicity.

In each replicate, fit the prediction model on the same linked
observations in $A\cap B$ using the replicate weights. Recompute
the fitted totals over each $B_m$, then repeat calibration,
select $\alpha$, and use the direct estimator if calibration is
rejected. If the original fit pools domains, use the same pooling
in each replicate. The same replicate weights are used for all
methods and domains.
Denoting the resulting MAX estimate by $\hat t_m^{*(r)}$, we use
\begin{equation}\label{eq:rwy_variance}
    \widehat V_*(\hat t_m^{\mathrm{MAX}})
       =\frac{1}{R-1}\sum_{r=1}^{R}
          (\hat t_m^{*(r)}-\bar t_m^*)^2,\qquad
    \bar t_m^*=\frac{1}{R}\sum_{r=1}^{R}\hat t_m^{*(r)},
    \quad R\geq2.
\end{equation}

For a linear benchmark, let $z_i$ denote a fixed unit-level quantity,
such as $y_i$, an auxiliary variable, or $1(i\in U_m)y_i$. Its values
are held fixed under repeated selection of $A$.
For a single bootstrap replicate, write $d_i^*=d_i^{*(r)}$,
suppressing the index $r$. The replicate weights give exactly
\begin{equation}\label{eq:rwy_linear}
    \Var_*\left(\sum_{i\in A}d_i^*z_i\right)
      =\sum_{s\in\mathcal S}
        \frac{N_s^2(1-f_s)}{n_s}s_{z,s}^2,
\end{equation}
where $s_{z,s}^2$ is the sample variance in $A^{(s)}$, computed with
divisor $n_s-1$, and census terms are zero. This reproduces the
usual SRSWOR variance estimator for a fixed linear total.
Variance estimation for MAX, whose prediction model and calibration
choice are recomputed in each replicate, requires the additional
conditions in Section~\ref{sec:variance_theory}.
Its finite-sample performance is examined separately in
Sections~\ref{sec:simulation} and \ref{sec:applications}.

\subsection{Variance consistency}\label{sec:variance_theory}

\citet{lp} develop design-based linearization and variance estimation for ridge calibration with data-dependent penalty parameters satisfying a convergence condition. Here, we give conditions for consistency of the RWY--FPC variance estimator for the complete MAX procedure.

Consider a fixed domain $m$. Collect the unit-level variables and
products needed for estimation in a vector $\bz_i\in\mathbb R^k$,
with fixed $k$. For example, least squares with one auxiliary
variable $x_i$ uses terms such as $1,x_i,y_i,x_i^2$, and $x_i y_i$.
Domain and source indicators are included where needed.
The values of $\bz_i$ are fixed under repeated selection of $A$.
The corresponding population moments, sample estimates, and
bootstrap versions are
\begin{equation*}
    \bmu_0=\frac{1}{N}\sum_{i\in U}\bz_i,\qquad
    \hat{\bmu}=\frac{1}{N}\sum_{i\in A}d_i\bz_i,\qquad
    \hat{\bmu}^*=\frac{1}{N}\sum_{i\in A}d_i^*\bz_i.
\end{equation*}
Thus the moments are averages of the entries of $\bz_i$.
They include the quantities needed for pooled model fitting and
calibration within the target domain.
Let $F_N$ describe the normalized total obtained with a fixed
calibration choice as a function of these moments. For a
fixed-dimensional least-squares fit and fixed $\alpha$, this
function is locally smooth when the required matrices are
nonsingular and the fitted variable has a nonzero residual after
projection on the hard-calibration variables, that is,
$C=\bq^\T\bD\bq>0$ in \eqref{residual}.
Known auxiliary totals enter $F_N$ as fixed arguments.
The proposition specifies the smoothness and moment conditions
needed for variance consistency of the complete MAX procedure.

\begin{proposition}[RWY--FPC variance consistency]\label{prop:rwy}
Suppose the SRSWOR design has a fixed number of independent strata.
Let $\mathcal S_0$ be the noncensus strata, and suppose
$n_0=\min_{s\in\mathcal S_0}n_s\to\infty$,
$\max_{s\in\mathcal S_0}n_s/n_0=O(1)$, and
$f_s\leq1-\epsilon$ for some $\epsilon>0$ on $\mathcal S_0$.
Assume
\begin{equation*}
    \max_{s\in\mathcal S}
    \frac{1}{N_s}\sum_{i\in U^{(s)}}\|\bz_i\|^4
       \leq C_z<\infty
\end{equation*}
and the following conditions.
\begin{enumerate}[label=(V\arabic*),leftmargin=*,labelsep=0.6em,topsep=3pt,itemsep=3pt]
    \item A deterministic function $F_N$ has uniformly bounded first
    and second derivatives, possibly after a smooth extension from
    a fixed neighborhood of $\bmu_0$.
    \item The estimator and its replicate version satisfy
    \begin{equation*}
        N^{-1}\hat t_m^{\mathrm{MAX}}=F_N(\hat{\bmu})+D_N,\qquad
        N^{-1}\hat t_m^*=F_N(\hat{\bmu}^*)+D_N^*,
    \end{equation*}
    where
    $E_pD_N^2=o(n_0^{-1})$ and
    $E_*D_N^{*2}=o_p(n_0^{-1})$.
    \item For $\ba_N=\nabla F_N(\bmu_0)$ and
    $v_N^2=\Var_p\{\ba_N^\T(\hat{\bmu}-\bmu_0)\}$,
    \begin{equation*}
        0<c\leq n_0v_N^2\leq C<\infty.
    \end{equation*}
\end{enumerate}
Then
\begin{equation*}
    \frac{\Var_*(\hat t_m^*)}
         {\Var_p(\hat t_m^{\mathrm{MAX}})}
      \longrightarrow_p1.
\end{equation*}
The variance based on $R_N$ independent replicates has the same
limit if $\kappa_N/R_N\to_p0$, where $\kappa_N$ is their conditional
standardized fourth central moment.
In particular, $\kappa_N=O_p(1)$ and $R_N\to\infty$ suffice.
\end{proposition}

Condition (V2) controls the squared differences between the actual
estimator and the smooth expression $F_N$. These differences can
arise when the selected value of $\alpha$ changes or calibration is
rejected and the direct estimator is used. If the differences
are zero except on exceptional events and are bounded on those
events, probabilities $o(n_0^{-1})$ under the design and
$o_p(n_0^{-1})$ under the bootstrap suffice. If the expressions agree
on a fixed-radius neighborhood of $\bmu_0$ and their difference is
bounded elsewhere, the population fourth-moment bound in the proposition gives the stronger
exceptional probability orders $O(n_0^{-2})$ under the design and
$O_p(n_0^{-2})$ under the bootstrap.
Acceptance conditions not determined by these moments need
separate probability control.

The population fourth-moment bound applies to the full vector
$\bz_i$, including its product terms.
The quantity $\kappa_N$ concerns the conditional distribution of
the replicate estimator $\hat t_m^*$ and controls the Monte Carlo
error from using finitely many replicates.
These are separate requirements.

The linear turnover and investment fits in
Section~\ref{sec:applications} have finite-moment representations
of the stated kind, subject to the fitting and acceptance conditions.
The two-part investment model requires an additional
estimating-equation argument. The five-neighbor vacancy predictor
requires a separate justification because its neighbors can
change when a new probability sample is drawn.
Confidence-interval coverage and cases with persistently unstable
acceptance decisions require further analysis.

\section{Simulation study}\label{sec:simulation}
\subsection{Population construction and comparison design}\label{sec:simulation_design}
We first compare the MSE of the point estimators: how closely repeated
estimates recover the true domain totals. A separate experiment below
assesses how accurately the bootstrap variance estimates represent the
design variances of those estimators.

The point-estimation experiment generated 20 independent finite
populations from~\eqref{eq:simulation-model} and evaluated 12 scenarios
in each population. Each population contained 60 domains, which coincided
with the sampling strata, with sizes evenly spaced from 220 to 500.
Within each population, 50 probability samples were selected independently
by simple random sampling without replacement in each stratum.
Here $n$ denotes the common domain sample size, so $n_m=n$. The samples
of sizes $n=15$ and $n=30$ were nested: the first 15 elements of the same
randomly ordered sample of 30 formed the smaller sample. The same samples
were used for every method and scenario. We treat $n=30$ as the main case
and $n=15$ as a stress test of limited overlap.

In this experiment $\bx_{mi}=(1,x_{mi})^\T$.
For domain $m=1,\ldots,M$ and unit $i\in U_m$, the population generator was
\begin{align}
 x_{mi}&=a_m+\xi_{mi},\qquad
 y_{mi}^{\star}=5+1.2x_{mi}+0.6a_m+\nu_{mi},\nonumber\\
 y_{mi}&=50+3x_{mi}+7y_{mi}^{\star}+1.5(y_{mi}^{\star}-5)^2+4u_m+\varepsilon_{mi}.
 \label{eq:simulation-model}
\end{align}
The variables $a_m,u_m,\xi_{mi},\nu_{mi}$ were mutually independent
standard normal variables and $\varepsilon_{mi}\sim\mathcal N(0,16)$ was
independent of them. The domain total $\sum_{i\in U_m}x_{mi}$ was known;
$y_{mi}^{\star}$ was observed for $i\in B_m$ and $y_{mi}$ for $i\in A_m$.
Writing $\bar x_m=N_m^{-1}\sum_{i\in U_m}x_{mi}$, auxiliary-source
inclusion was generated as
\[
 p_{mi}(\rho,\lambda)=\Pr(\delta_{mi}=1\mid U)
 =\operatorname{expit}\left\{
 c_{\rho,\lambda}+0.7x_{mi}-0.4\bar x_m+
 \lambda(\nu_{mi}+\varepsilon_{mi}/4)/\sqrt{2}\right\}.
\]
For each realized population and each pair $(\rho,\lambda)$, the intercept
$c_{\rho,\lambda}$ was chosen so that
$N^{-1}\sum_{m=1}^{M}\sum_{i\in U_m}p_{mi}(\rho,\lambda)=\rho$.
Thus $\rho$ is the expected proportion of population units in $B$.
We crossed $\rho=0.20,0.40,0.70$, labeled
L, M and H, with $\lambda=0$ (missing at random, MAR) and $\lambda=1$
(not missing at random, NMAR).
For each unit, a single $\zeta_{mi}\sim\operatorname{Unif}(0,1)$ was drawn,
independently across units and independently of the population variables.
The same draw was reused for all coverage and mechanism settings through
\[
 \delta_{mi}^{(\rho,\lambda)}
 =1\{\zeta_{mi}\leq p_{mi}(\rho,\lambda)\}.
\]
This links the source memberships across scenarios. Each realized source
$B$ was then held fixed over the repeated probability samples.

The working predictor was fitted by weighted least squares on the pooled
$A\cap B$, with weights $N_m/n$. The richer basis C used the regressors
$1,x,y^{\star},(y^{\star}-5)^2$; basis M omitted the quadratic term.
Crossing the two bases with the six source settings gave the 12 scenarios.
For each probability sample and scenario, the fitted function $\hat g$
was evaluated on both the overlap $A\cap B$ and the full source $B$.
Its predictions supplied the sample values $v_i=\hat y_i$ on $A\cap B$
and $v_i=0$ on $A\setminus B$, and the domain benchmark
$t_{v,m}=\sum_{i\in B_m}\hat y_i$.
Thus both parts of the calibration equation used the same fit.

We compared the following eight procedures. The two operational weight
restrictions in Section~\ref{sec:selection}, item~\ref{item:weightchecks},
are $w_i>0$ and $w_i/d_i\leq25$ for every $i\in A_m$.
\begin{description}
 \item[$\mathrm{GREG}$.] The direct benchmark using the known domain size
 and total of $x$.
 \item[$\mathrm H_x$.] Hard calibration to the counts inside and outside
 $B_m$ and the total of $x$, without the fitted-total equation. This
 standalone control retains hard-system numerical, balance and
 positive-total checks; it does not require fitted values or impose
 the two weight restrictions.
 \item[$\mathrm{MC}_{\mathrm{ref}}$.] The MC procedure of
 \citet{sbc}, as implemented in this simulation: exact calibration to the counts inside and outside $B_m$ and the fitted total,
 without the $x$-total equation. It retains the original uncentered
 calibration system and the prediction-variation check on uncentered
 fitted values.
 \item[$\mathrm{MC}_0$.] Matched exact calibration to the same two counts
 and fitted total, using the common numerical preparation and acceptance
 rules of $\MC$, with the $x$-total equation omitted.
 \item[$\mathrm{MC}_x^{\mathrm{raw}}$.] The exact endpoint $\alpha=1$ with
 the $x$-total equation, omitting only the two weight restrictions.
 Support, finiteness, numerical balance and positive-total checks remain.
 \item[$\MC$.] The exact endpoint $\alpha=1$ with all the operational
 acceptance checks used by MAX.
 \item[$\mathrm{MAX}$.] The largest accepted contribution on the
 prespecified grid, as defined in Section~\ref{sec:selection}.
 \item[$\mathrm{BOUNDED}$.] Exact calibration to all hard and fitted
 totals under the prescribed bounds on individual weight ratios.
\end{description}
The primary comparison is between MAX and $\MC$. The alternatives to
GREG retain their specified checks and use $\hat t_m^F$ when calibration
is rejected. Thus every sampled domain contributes to the comparison,
including cases in which calibration is rejected.

For a fixed scenario, let $e_{hrmj}=\hat t_{hrmj}-t_{hm}$, where $h$
indexes populations, $r$ samples and $j$ methods. A squared error
$e_{hrmj}^2$ describes one realized sample. Its average over the 50 samples
estimates the design MSE for that domain and fixed population/source pair.
We further average over domains and populations, reporting
\begin{align*}
 R_j&=\frac{1}{20\cdot50\cdot60}
       \sum_{h=1}^{20}\sum_{r=1}^{50}\sum_{m=1}^{60}
       (e_{hrmj}/t_{hm})^2,\\
 Q_j&=\frac{1}{20\cdot50\cdot60}
       \sum_{h=1}^{20}\sum_{r=1}^{50}\sum_{m=1}^{60}e_{hrmj}^2.
\end{align*}
Here $R_j$ estimates the average relative MSE, normalized by the squared
domain total, whereas $Q_j$ estimates the average MSE in the original
units squared. The reported percentage reduction against method $k$ is
$G_{j:k}=100(1-R_j/R_k)$; positive $G_{\mathrm{MAX}:k}$ favors MAX.
To quantify Monte Carlo uncertainty, we first average the squared errors
over the 50 samples and 60 domains within each population. The resulting
20 independent population-level pairs of averages are used in a
first-order ratio expansion and a $t_{19}$ critical value. This calculation
preserves the dependence between methods evaluated on the same samples.
Each reported 95\% interval concerns one comparison in one scenario.

\subsection{Point-estimation results}
\begin{figure}[htbp]
\centering
\includegraphics[width=\linewidth]{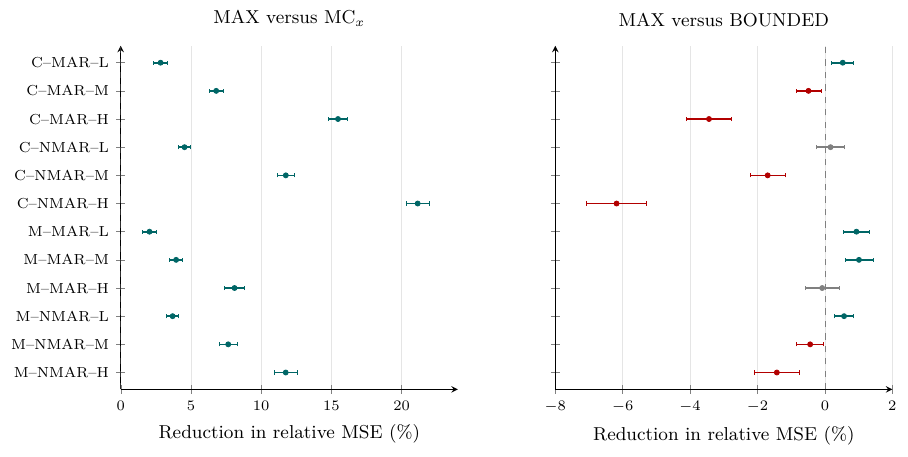}
\caption{Relative-MSE reduction of MAX against matched operational $\MC$ (left) and BOUNDED (right), $n=30$. Bars are paired pointwise 95\% Monte Carlo intervals based on 20 independent population/source configurations. A positive value favors MAX}\label{fig:synthetic-risk}
\end{figure}

Figure~\ref{fig:synthetic-risk} shows the main $n=30$ comparisons.
MAX reduced relative MSE against $\MC$ by 2.05--21.14\%; all
12 pointwise intervals were positive. Against $\mathrm{MC}_{\mathrm{ref}}$,
reductions were 9.69--36.28\%, again with positive intervals in all
scenarios. The unscaled MSE measure $Q_j$ gave the same direction for
both $\MC$ and $\mathrm{MC}_{\mathrm{ref}}$. MAX also improved on GREG in all 12 $n=30$ scenarios, with
relative-MSE reductions of 3.75--53.86\% and positive pointwise intervals.

The matched endpoint comparison isolates what the relaxation accomplishes
within the chosen operational rules. Whenever $\MC$ was accepted,
MAX selected $\alpha=1$ and returned the same total. When both procedures
rejected calibration they used the same fallback. The entire aggregate
squared-error difference was exactly attributable
to the additional sample--domain cases accepted by MAX; outside that set the estimates
agreed. MAX increased acceptance by 7.35--11.69 percentage points at
$n=30$. This decomposition explains the observed gains, but does not
imply that every additionally accepted estimate is more accurate.

BOUNDED remained a strong comparator. Relative-MSE reductions of MAX
against BOUNDED ranged from $-6.18$\% to $1.01$\% at $n=30$: four
pointwise intervals favored MAX, six favored BOUNDED and two included
zero. The largest disadvantage of MAX occurred under C--NMAR--H.
MAX therefore improves the response to hard-endpoint rejection without
dominating exact box-constrained calibration. The aggregated results also
do not imply improvement in every domain.

The auxiliary controls clarify this interpretation. Adding the $x$-total
equation, comparing $\MC$ with $\mathrm{MC}_0$, produced gains ranging
from $-6.92$\% to $34.42$\% at
$n=30$. Because adding an equation changes the acceptance set, this is not
a pure information effect. $\mathrm{MC}_0$ agreed with
$\mathrm{MC}_{\mathrm{ref}}$ to numerical precision. 

The comparison with $\mathrm{MC}_x^{\mathrm{raw}}$ shows the cost of
the two operational weight restrictions. If any exact-calibration weight
is nonpositive or exceeds $25d_i$, $\MC$ rejects the entire calibration
solution and uses $\hat t_m^F$.
The raw endpoint retains that exact solution whenever its other checks
are satisfied, even if one of these two weight restrictions fails. At
$n=30$, $\MC$ had 0.23--34.00\% greater relative MSE than
$\mathrm{MC}_x^{\mathrm{raw}}$; the separate Monte Carlo intervals
favored the raw endpoint in 11 of the 12 scenarios. Thus imposing these
restrictions and using a direct estimate upon rejection can reduce
point-estimation accuracy.

MAX recovered some of the benefit of exact calibration by accepting a
smaller proxy contribution when the endpoint was rejected. It did not
uniformly improve on the raw endpoint: the separate Monte Carlo
intervals favored MAX in six scenarios and the raw endpoint in three,
with three intervals including zero. Among the eight estimation procedures, the
raw endpoint had the smallest estimated relative MSE in one scenario,
MAX in five and BOUNDED in six. These results support MAX as an
improvement over exact calibration under the same operational
restrictions; they do not establish it as a minimum-MSE procedure.

At $n=15$, MAX still improved on $\MC$ in all scenarios
(0.74--22.68\%, with positive pointwise intervals), but low source
coverage left approximately 84\% of sample--domain cases using $\hat t_m^F$. At $n=30$,
calibration acceptance was about 70\% at low coverage and 97--98\% at
medium or high coverage. Against BOUNDED the $n=15$ gains ranged from
$-11.49$\% to $2.98$\%. The reported MSE includes the errors of $\hat t_m^F$ whenever
calibration is rejected. Thus the comparisons also reflect the frequent
use of direct estimation when the overlap is small.

\subsection{RWY--FPC variance assessment}
This experiment assesses the accuracy of MAX bootstrap variance
estimates and the coverage of the resulting normal intervals, with the
finite population and auxiliary source held fixed.
We generated ten independent finite populations using
\eqref{eq:simulation-model}, with all coefficients and distributions as
in Section~\ref{sec:simulation_design}. Each population contained six
domains, coinciding with the sampling strata, of sizes 220, 276, 332,
388, 444 and 500. For each population, the six auxiliary-source settings
were generated by the same inclusion probabilities and shared uniform
variables as in Section~\ref{sec:simulation_design}. Combining them with
the C and M prediction bases again gave 12 scenarios. Each
population realization was held fixed throughout its conditional
repeated-sampling assessment. The conclusions of this experiment concern these fixed
population/source configurations.

For each population we selected 200 independent stratified SRSWOR
samples, with $n=30$ units per domain, and used the same samples in all
12 scenarios. The $n=60$ samples were constructed by adding, independently
within each domain, a simple random sample of 30 units from those outside
the corresponding $n=30$ sample. Both sample sizes therefore follow the
stated design, and their comparison is paired. The working predictor
was fitted by weighted least squares on the pooled overlap, using
$d_i=N_m/n$, and all estimation and acceptance rules were unchanged.
Because the population here has six domains, the pooled predictor uses
less training data than in the 60-domain point-estimation experiment.

Within each of the 200 probability samples, 199 RWY--FPC replicates
were generated using~\eqref{eq:rwy_weights}. Each replicate refitted the
predictor, recomputed its fitted total on the fixed source, and repeated
calibration and the selection of $\alpha$, including the use of
$\hat t_m^F$ when required. The replicate estimates gave
$\widehat V_*$ in~\eqref{eq:rwy_variance}. Separately, for each population and sample size, an independent set of
$1\,000$ probability samples was evaluated in all 12 scenarios. The
sample variance of the resulting estimates gave the reference design
variance of MAX in each domain. The reference samples for $n=30$ and
$n=60$ were independent of one another and of the 200 evaluation samples.

We also computed GREG estimates and their RWY--FPC variance estimates on
the same 200 evaluation samples, and GREG reference variances on the
separate reference samples. Its normal-interval coverage and variance
ratios are reported below to assess whether similar coverage
limitations occur without MAX's calibration selection.

Table~\ref{tab:synthetic-variance} summarizes the agreement between the
bootstrap variance estimates and the reference design variances using
the ratio $K$. For MAX in population $h$ and domain $m$, let $t_{hm}$ be the
true total, $\overline{\widehat V}_{hm}$ the mean bootstrap variance
estimate over the 200 evaluation samples, and
$\widehat V_{hm}^{\mathrm{ref}}$ the reference variance from the separate
$1\,000$ samples. We divide each variance by $t_{hm}^{2}$ and compare
the averages of these normalized variances, giving equal weight to the
six domains and ten populations:
\[
 K=\frac{\displaystyle\sum_{h=1}^{10}\sum_{m=1}^{6}
           \overline{\widehat V}_{hm}/t_{hm}^{2}}
         {\displaystyle\sum_{h=1}^{10}\sum_{m=1}^{6}
           \widehat V_{hm}^{\mathrm{ref}}/t_{hm}^{2}}.
\]
Thus $K=1$ indicates agreement between the average normalized bootstrap
and reference variances; $K>1$ indicates a larger bootstrap average,
and $K<1$ a smaller one. At $n=30$, MAX's $K$ ranged from 0.998 to 1.289,
with the largest upward deviation under C--NMAR--H. At $n=60$ the range
was 0.969--1.080.

Coverage in Table~\ref{tab:synthetic-variance} concerns the intervals
$\hat t_m^{\mathrm{MAX}}\pm1.96\sqrt{\widehat V_*}$.
For each evaluation sample, we record the fraction of its six domain
intervals containing their corresponding true domain totals. We average these fractions over
the 200 samples within each population and then over the ten
populations. To quantify the uncertainty due to the finite number of
simulation samples, let $s_h^2$ be the sample variance of the 200
fractions in population $h$. The estimated variance of that population's
mean coverage is $s_h^2/200$. Since the ten populations are evaluated
independently, the Monte Carlo standard error of their average coverage
is $\{\sum_{h=1}^{10}s_h^2/(10^2\cdot200)\}^{1/2}$. We multiply coverage and
its standard error by 100 when reporting percentages. The pointwise
Monte Carlo intervals below use the estimated coverage plus or minus
1.96 times this standard error. They describe simulation uncertainty
conditional on the ten fixed population/source configurations.

Although $K$ was closer to one at $n=60$ than at $n=30$ in most
scenarios, this did not ensure coverage at the nominal 95\% level. MAX coverage ranged from 92.07--95.52\% at $n=30$ and
92.87--94.33\% at $n=60$; all twelve $n=60$ pointwise Monte Carlo
intervals had upper limits below 95\%. The corresponding GREG coverage
at $n=60$ was 93.28--93.48\%, despite variance calibration ratios of
0.979--0.982. Thus the remaining interval problem cannot be attributed
solely to changes in MAX's calibration decisions. For MAX at $n=60$, the true total lay
above the upper limit in 4.26--5.66\% of samples and below the lower
limit in 1.26--1.77\%, revealing appreciable tail imbalance.

The bootstrap variance estimates were closer on average to the reference
design variances at $n=60$, while normal-interval coverage remained
below its nominal level in all 12 scenarios at this sample size. Variance estimation and
interval construction therefore require separate assessment. We retain
RWY--FPC for estimating precision in the real applications, with the
finite-sample coverage limitations above.

\begin{table}[tbp]
\centering\small
\caption{RWY--FPC assessment for MAX on ten fixed populations. $K$ is the ratio of the mean normalized bootstrap variance to the independently estimated mean normalized design variance. Coverage is that of the normal 95\% interval, in percent.}
\label{tab:synthetic-variance}
\begin{tabular}{lrrrr}\toprule
 & \multicolumn{2}{c}{$n=30$} & \multicolumn{2}{c}{$n=60$}\\
Scenario & $K$ & Coverage & $K$ & Coverage\\\midrule
C--MAR--L & 1.004 & 92.29 & 0.977 & 92.93 \\
C--MAR--M & 1.045 & 92.95 & 0.994 & 93.40 \\
C--MAR--H & 1.175 & 94.33 & 1.040 & 93.97 \\
\addlinespace[2pt]
C--NMAR--L & 1.018 & 92.33 & 0.991 & 93.29 \\
C--NMAR--M & 1.117 & 93.88 & 1.018 & 93.96 \\
C--NMAR--H & 1.289 & 95.52 & 1.080 & 94.33 \\
\addlinespace[2pt]
M--MAR--L & 0.998 & 92.41 & 0.969 & 92.87 \\
M--MAR--M & 1.014 & 92.35 & 0.976 & 93.05 \\
M--MAR--H & 1.073 & 92.65 & 1.001 & 93.02 \\
\addlinespace[2pt]
M--NMAR--L & 1.014 & 92.07 & 0.983 & 92.91 \\
M--NMAR--M & 1.077 & 93.23 & 0.995 & 93.46 \\
M--NMAR--H & 1.153 & 93.68 & 1.027 & 93.40 \\
\bottomrule\end{tabular}
\end{table}

\FloatBarrier

\section{Applications to Lithuanian business surveys}\label{sec:applications}

\subsection{Data and implementation}
We apply the estimators to three enterprise surveys conducted by the State Data Agency (Statistics Lithuania): monthly turnover, annual investment in tangible assets, and quarterly job vacancies. Each probability sample $A$ is linked to an auxiliary source $B$ containing a proxy $y_i^{\star}$ for the study variable $y_i$. In all three applications, the fully observed auxiliary vector is $\bx_i=(1,x_i)^\T$. The sources differ in their coverage and relationship to the survey outcome, and the domains differ in their relationship to the sampling strata. Population outcomes outside $A$ are unavailable, so the empirical comparisons concern estimated sampling precision; design MSE cannot be evaluated directly.

\emph{Monthly turnover of service enterprises.} We analyze all twelve months of 2024, with 71 domains defined by four-digit codes of the Statistical Classification of Economic Activities in the European Community (NACE). The study frame contains about $41\,070$ enterprises per month, with $4\,417$--$4\,466$ in $A$. The source $B$, covering $27\,290$--$27\,979$ enterprises, supplies monthly turnover derived from value-added tax declarations. This measure serves as $y_i^{\star}$, while the fully observed $x_i$ is annual turnover from the register. The predictor is
\[
\hat y_i=\hat\beta_0+\hat\beta_1y_i^{\star},\qquad i\in B,
\]
where the coefficients are estimated by design-weighted least squares on $A\cap B$. Annual turnover $x_i$ enters the hard calibration equations. Thus calibration uses its known total in addition to the information provided by the tax-derived monthly proxy.

\emph{Annual investment in tangible assets.} The study variable is annual investment in 2023, obtained by summing the four quarterly survey observations. The 80 domains are defined by two-digit NACE codes. The study frame contains $67\,781$ enterprises, with $8\,419$ in $A$. The source $B$ contains $9\,004$ enterprises with same-year investment information from the structural business statistics survey. This cut-off source covers enterprises satisfying specified size thresholds, and its investment values provide $y_i^{\star}$. The fully observed $x_i$ is the number of employees recorded in the statistical business register.

Investment has many zero values and a right-skewed distribution among positive observations. We therefore use a two-part predictor, fitted on $A\cap B$. Write
\[
\bm{r}_i=\{1,\log(1+y_i^{\star}),\log(1+x_i)\}^\T.
\]
The first part is a design-weighted logistic regression for the probability of positive investment, with fitted probability
\[
\hat p_i=\{1+\exp(-\hat{\bm{\gamma}}^\T\bm{r}_i)\}^{-1}.
\]
The second part is a design-weighted linear regression of $\log(1+y_i)$ on $\bm{r}_i$, using the positive observations in the overlap. Let $\hat\mu_i=\hat\bbeta^\T\bm{r}_i$ denote its fitted log-scale value and $\hat\sigma_+^2$ its estimated residual variance. The resulting predictor is
\[
\hat y_i=\hat p_i\left\{\exp(\hat\mu_i+\hat\sigma_+^2/2)-1\right\},\qquad i\in B.
\]
Here the exponential term converts the fitted positive-part response to the original scale with a lognormal correction, and $\hat p_i$ accounts for the probability of a positive response. For comparison, we also fit a single design-weighted linear regression of $y_i$ on $\bm{r}_i$. The two predictors are assessed separately using the same frame, samples, and calibration conditions.

\emph{Quarterly job vacancies.} The study variable is the number of vacancies at the end of each quarter of 2024, with 60 municipalities as domains. The study frame contains about $32\,170$ enterprises per quarter; $A$ contains $6\,975$--$7\,198$ enterprises and the linked web source $B$ contains $10\,951$--$12\,128$. The proxy $y_i^{\star}$ is the number of online job advertisements aggregated over the six weeks preceding the quarter end. The fully observed $x_i$ is employment at the end of the quarter. Municipalities cross the sampling strata, which are based on activity and enterprise size.

We use a five-neighbor regression predictor fitted on $A\cap B$. Gower distances are computed from the advertisement count, employment, and county, with county treated as a nominal categorical variable. For the county variable, the dissimilarity is zero for enterprises in the same county and one otherwise. For the five selected donors $\mathcal N_5(i)\subset A\cap B$ and their distances $D_{ij}$ from enterprise $i$, the fitted value is
\[
\hat y_i=
\frac{\sum_{j\in\mathcal N_5(i)}d_jy_j/(D_{ij}+10^{-8})}
     {\sum_{j\in\mathcal N_5(i)}d_j/(D_{ij}+10^{-8})},\qquad i\in B.
\]
Thus a donor receives more weight when it is closer to the enterprise being predicted or represents more enterprises under the sampling design.

In all three applications, the predictors are fitted for each period using overlap observations pooled across domains. The fitted function is evaluated for all enterprises in $B$, and its values are summed within domains to obtain the proxy benchmarks used in calibration. GREG is the common comparator and the direct estimator used when calibration is rejected.

The RWY bootstrap uses the survey strata, with sampling fractions $f_s=n_s/N_s$ and design weights $d_i=N_s/n_s$. Each replicate refits the predictor, recomputes its benchmark on $B$, and repeats each estimator's calibration and acceptance decisions. We use the resulting estimates to assess both domain precision in Section~\ref{sec:domain_precision} and overall-total precision in Section~\ref{sec:overall_precision}. Each replicate uses one common set of weights for every domain and method within a period. Summing the domain estimates within each replicate preserves the covariances needed to estimate the variance of the overall total.

\subsection{Domain precision and use of calibration}\label{sec:domain_precision}
The standard error (SE) is the square root of the bootstrap variance
estimate. We use $R=1\,999$ RWY--FPC replicates for each of the
18 configurations: twelve turnover months, two investment predictors,
and four vacancy quarters. Table~\ref{tab:realall} summarizes the
domain-level coefficient of variation (CV), defined as
$100\,\mathrm{SE}/|\hat t_m|$, and the ratios of MAX SE to each
comparator's SE. The ratios use pairs with positive SE. This excludes
128 fully observed turnover domain--month combinations and three
fully observed investment domains for each predictor. The remaining
$1\,118$ domain--period--predictor records are summarized descriptively;
the same domain can appear in several months or quarters, and both
investment predictors use the same survey observations. These records
therefore do not represent $1\,118$ independent experiments.

\begin{table}[htbp]
\centering\footnotesize
\setlength{\tabcolsep}{3pt}
\caption{Domain precision with $R=1\,999$ replicates in every configuration.
Entries are medians [first quartile, third quartile] over records with
positive SE. Ratios below one favor MAX.}\label{tab:realall}
\begin{tabular}{lrrrrr}\toprule
 & & & \multicolumn{3}{c}{MAX SE / comparator SE}\\
\shortstack[l]{Application /\\predictor} & Records & MAX CV (\%) & GREG & $\MC$ & BOUNDED\\\midrule
\shortstack[l]{Turnover /\\linear} & 724 & 5.84 [2.96, 12.27] & 0.871 [0.560, 1.003] & 0.982 [0.803, 1.000] & 1.024 [1.000, 1.487] \\
\shortstack[l]{Investment /\\two-part} & 77 & 15.58 [11.65, 22.13] & 1.000 [0.922, 1.021] & 1.000 [0.978, 1.000] & 1.000 [0.999, 1.007] \\
\shortstack[l]{Investment /\\linear} & 77 & 17.24 [11.98, 23.52] & 1.000 [0.968, 1.108] & 1.000 [0.992, 1.002] & 1.000 [0.993, 1.000] \\
\shortstack[l]{Vacancies /\\five-neighbor} & 240 & 20.52 [12.23, 30.86] & 0.882 [0.725, 1.000] & 0.975 [0.904, 0.998] & 1.101 [1.009, 1.548] \\
\bottomrule\end{tabular}
\end{table}

For turnover, the median MAX/GREG SE ratio was 0.871, with smaller
MAX SE in 459 of 724 records. For vacancies, the corresponding values
were 0.882 and 176 of 240. The median ratio was below one in every
turnover month and vacancy quarter. The interquartile ranges show
considerable variation across domains, especially for turnover.
Against matched exact calibration $\MC$, the median ratios were
0.982 and 0.975, with smaller MAX SE in 428 turnover and 190 vacancy
records. Thus the additional precision gained by relaxing the proxy
constraint was typically smaller than the gain relative to GREG.

Investment results depended on both the domain and the predictor.
Both predictors gave median MAX/GREG and MAX/$\MC$ SE ratios of one.
MAX had smaller SE than GREG in 34 of 77 domains with the two-part
predictor and 28 of 77 with the linear predictor. The median MAX CV
was 15.58\% for the two-part predictor and 17.24\% for the linear
predictor. These summaries show useful gains in some domains, without
a general improvement across the investment domains.

BOUNDED remained a strong comparator. The median MAX/BOUNDED SE ratio
was 1.024 for turnover and 1.101 for vacancies; both investment medians
were one. The raw exact endpoint also often had smaller SE than MAX:
the median MAX/$\mathrm{MC}_x^{\mathrm{raw}}$ ratios were 1.038 for
turnover and 1.090 for vacancies. As in the simulations, the precision
benefit of MAX is most clearly expressed relative to exact calibration
subject to the same weight restrictions.

In the observed samples, MAX retained calibration in 107 turnover and
20 vacancy domain--period combinations where $\MC$ used GREG. Of these,
106 and 15, respectively, retained a positive proxy contribution;
the others used the hard-only endpoint $\alpha=0$. The corresponding
investment counts were seven domains for the two-part predictor and
five for the linear predictor, all with positive proxy contributions.
MAX therefore extends the use of calibration when the exact endpoint
is rejected, although acceptance alone does not imply smaller SE.
All precision comparisons include each method's use of GREG when
calibration is rejected.

\subsection{Overall totals and differences across domains}\label{sec:overall_precision}
Table~\ref{tab:realtarget} reports precision for the overall total in
each configuration. Within each bootstrap replicate, we sum the
domain estimates to obtain the overall total. Its variance estimate
therefore includes the covariances between domain estimates.
Months and quarters are assessed separately.

\begin{table}[htbp]
\centering\small
\caption{Precision of overall study-frame totals, with $R=1\,999$
replicates in all 18 configurations. Ratios are MAX SE divided by the
comparator's SE.}\label{tab:realtarget}
\begin{tabular}{lrrrr}\toprule
 & & \multicolumn{3}{c}{MAX SE / comparator SE}\\
Configuration & MAX CV (\%) & GREG & $\MC$ & BOUNDED\\\midrule
Turnover, January & 8.64 & 1.061 & $0.999^{\dagger}$ & 1.776 \\
Turnover, February & 1.68 & 0.945 & 0.974 & 1.112 \\
Turnover, March & 1.75 & $0.987^{\dagger}$ & 0.970 & 1.208 \\
Turnover, April & 1.91 & 0.929 & 0.966 & 1.164 \\
Turnover, May & 1.80 & 0.793 & 0.980 & 1.338 \\
Turnover, June & 1.63 & 0.934 & 0.956 & 1.191 \\
Turnover, July & 1.52 & 0.944 & 0.965 & 1.192 \\
Turnover, August & 1.60 & 0.931 & 0.962 & 1.260 \\
Turnover, September & 2.06 & $0.977^{\dagger}$ & 0.978 & 1.081 \\
Turnover, October & 1.77 & 0.948 & 0.983 & 1.189 \\
Turnover, November & 1.86 & 0.920 & 0.956 & 1.215 \\
Turnover, December & 2.10 & 0.945 & 0.959 & 1.138 \\
\addlinespace[2pt]
Investment, two-part & 3.98 & $0.987^{\dagger}$ & 0.969 & 1.150 \\
Investment, linear & 4.12 & 1.036 & $0.998^{\dagger}$ & 1.023 \\
\addlinespace[2pt]
Vacancies, Q1 & 1.51 & 0.956 & 0.987 & 1.075 \\
Vacancies, Q2 & 1.31 & 0.841 & 0.954 & 1.090 \\
Vacancies, Q3 & 1.29 & 0.851 & 0.980 & 1.061 \\
Vacancies, Q4 & 1.53 & 0.892 & 0.986 & 1.055 \\
\bottomrule\end{tabular}
\tabnote{$\dagger$ A paired approximate 95\% Monte Carlo interval for
the SE ratio includes one. These intervals use a delete-one jackknife
of the log ratio, removing the same bootstrap replicate from both
methods. They quantify finite-replication uncertainty in the SE
comparison, not uncertainty about the population total, and are
calculated separately for each comparison; the 95\% level does not
apply to simultaneous coverage of all comparisons.}
\end{table}

MAX had smaller estimated overall-total SE than $\MC$ in all
18 configurations, with ratios from 0.954 to 0.999. The differences
for January turnover and investment with the linear predictor were
small relative to their Monte Carlo uncertainty. Compared with GREG,
MAX had smaller SE in eleven turnover months and all four vacancy
quarters. January turnover was an exception, with a ratio of 1.061.
For investment, the MAX/GREG ratio was 0.987 with the two-part
predictor and 1.036 with the linear predictor. The two-part
predictor's difference from GREG, and those for March and September
turnover, were also small relative to Monte Carlo uncertainty.

BOUNDED had smaller estimated overall-total SE in every configuration.
The MAX/BOUNDED ratios ranged from 1.023 to 1.776, with the largest
difference in January turnover. Thus a lower median domain SE need
not translate into a smaller SE for the overall total: aggregation
depends on the magnitudes of domain variances and their covariances.
The MAX CV for January turnover was 8.64\%, compared with
1.52--2.10\% in the other months. For vacancies, overall-total CVs were 1.29--1.53\%, well below the
20.52\% median for domains.

The domain summaries also conceal unfavorable cases. For example,
in one turnover domain in November, MAX had 6.619 times the GREG SE.
Some domain SE estimates remained sensitive to infrequent bootstrap
outcomes: the largest contribution of a single replicate to MAX's
centered sum of squares was 25.9\%. Thus the typical reductions in
estimated SE coexist with substantial increases in some domains.
In the observed samples, MAX retained a calibrated estimate in domains
where matched exact calibration was rejected; in many domains, it also
had smaller estimated SE than GREG or matched exact calibration. Because the
unobserved population outcomes are unavailable, these comparisons
concern estimated precision rather than true MSE or interval coverage.

\FloatBarrier

\section{Discussion}\label{sec:discussion}

Selective relaxation can retain incomplete-source information when exact model calibration produces unacceptable weights. MAX selects a point on a specified calibration path that preserves the population-count and known auxiliary-total equations. It coincides with the exact endpoint whenever that endpoint meets the common acceptance conditions. The procedure therefore extends the use of calibration in difficult samples while retaining accepted exact-calibration estimates. Matched comparisons distinguish this effect from the effects of adding the known auxiliary-total equation or changing the acceptance conditions.

The main synthetic experiment supports MAX relative to operational exact calibration, with substantial variation across settings. Bounded exact calibration has lower relative MSE in several of the studied scenarios. It searches the full box-constrained exact-calibration set, including solutions outside the MAX line. Partial calibration can also remain acceptable when bounded exact calibration is infeasible. Selecting the largest admissible proxy contribution does not minimize MSE. The relative performance of these procedures depends on the information in the proxy, the overlap and the restrictions imposed on the weights, as anticipated by the broader calibration literature \citep{bb,gt}.

The theoretical results address point and variance estimation under different conditions. The uniform rate result permits data-dependent selection along the path. Consistency of the variance estimator requires stronger moment conditions and control of departures from a smooth reference estimator. In a regular setting, acceptance of the full-calibration endpoint can stabilize, and the variance result provides an inference justification for that setting. The finite-sample gains from partial calibration may arise when acceptance decisions are less stable. The current variance argument does not cover the five-neighbor vacancy predictor, and a nonlinear hurdle fit requires justification beyond the fixed-moment argument. Repeating the full fitting and selection procedure in each bootstrap replicate is necessary for the proposed implementation but does not by itself establish its validity for every predictor.

The empirical results also distinguish variance calibration from interval coverage. Normal intervals have inadequate coverage in some small-domain settings, despite improvements in point-estimation MSE. In the applications, estimated standard errors describe precision under the sampling design. Even with $1\,999$ replicates, a few unusual replicate estimates contribute substantially to the estimated variance in some domains. The turnover and vacancy results show estimated-precision gains over GREG in many domains, while investment results are mixed. Bounded exact calibration has smaller estimated standard errors for the overall totals in all 18 configurations. These applications extend the settings of \citet{sbc} by assessing selective relaxation and its uncertainty. The resulting domain estimates could subsequently be used in an area-level model; assessing the additional assumptions and gains of that step remains a separate task.

\appendix
\section{Proofs of the stated results}\label{app:proofs}

\begin{proof}[Proof of Proposition~\ref{prop:path}]
Weighted projection gives $\bH^\T\bD\bq=\bm 0$ and
$\bv^\T\bD\bq=\bq^\T\bD\bq=C$.
Since $\bH^\T\bw_0=\bt_{h,m}$, equation \eqref{path} preserves
the hard equations and gives
$\bv^\T\bw_\alpha=\bv^\T\bw_0+\alpha a=t_{v,m}-(1-\alpha)a$.
Multiplication by $\by$ gives \eqref{identity}, and the endpoint
expression gives \eqref{affine}.

For $\bw=\bw_0+\bs$ with $\bH^\T\bs=\bm 0$, put
$z=\bv^\T\bs=\bq^\T\bs$.
Orthogonality to the hard-calibration adjustment and the
Cauchy--Schwarz inequality give
\begin{align*}
    \Phi(\bw)&=(\bw-\bd)^\T\bD^{-1}(\bw-\bd)
       =\Phi(\bw_0)+\bs^\T\bD^{-1}\bs,\\
    \bs^\T\bD^{-1}\bs&\geq z^2/C.
\end{align*}
Equality holds only at $\bs=\bD\bq z/C$.
Taking $z=a$ gives $\bw_1$, the unique minimizer of $\Phi$ subject to
the exact-calibration equations.
Positive definiteness of $\bD^{-1}$ ensures uniqueness.
If $a=0$, the path is constant; otherwise its remaining fitted-total
discrepancy decreases in absolute value as $\alpha$ increases.
\end{proof}

\begin{proof}[Proof of Theorem~\ref{thm:uniform}]
Use the normalized fitted variable $f$ and put
\begin{equation*}
    \hat{\bbeta}_0=
       \overline{\bG}^{-1}N_m^{-1}
          \sum_{i\in A_m}d_i\bh_i y_i,\qquad
    \hat{\bkappa}_f=
       \overline{\bG}^{-1}N_m^{-1}
          \sum_{i\in A_m}d_i\bh_i f_i.
\end{equation*}
Since
$N_m^{-1}\sum_{i\in A_m}d_i\|\bh_i\|^2
 =\operatorname{tr}(\overline{\bG})=\Op(1)$,
Cauchy--Schwarz and (U2) imply
$\hat{\bbeta}_0=\Op(1)$ and $\hat{\bkappa}_f=\Op(1)$.
Exactly,
\begin{align}
    \frac{\hat t_{m,0}-t_m}{N_m}
       &=\E_m(y)-\E_m(\bh)^\T\hat{\bbeta}_0
         =\Op(r_N),\label{Herror}\\
    \frac{a_f}{N_m}
       &=-\E_m(f)+\E_m(\bh)^\T\hat{\bkappa}_f
         =\Op(r_N).\label{aerror}
\end{align}
Another Cauchy--Schwarz bound gives
\begin{equation*}
    \hat\beta_{q_f}^{\,2}
       =\frac{(\bq_f^\T\bD\by)^2}{C_f^2}
       \leq
       \frac{N_m^{-1}\sum_{i\in A_m}d_i y_i^2}{C_f/N_m}
       =\Op(1).
\end{equation*}
Scale invariance and \eqref{identity} therefore imply
\begin{equation*}
    \sup_{0\leq\alpha\leq1}
    \frac{|\hat t_{m,\alpha}-t_m|}{N_m}
    \leq
    \frac{|\hat t_{m,0}-t_m|}{N_m}
      +\frac{|a_f|}{N_m}|\hat\beta_{q_f}|
    =\Op(r_N).
\end{equation*}
On the high-probability event in the theorem, the selected
estimator's error is bounded by the maximum of the path error and
the direct-estimator error. Equation \eqref{Herror} also controls
a separately selected $\alpha=0$ endpoint.
The algorithm has a specified finite output or uses the direct
estimator on the remaining events. Their probability tends to zero,
preserving the $O_p$ conclusion.
\end{proof}

\begin{proof}[Proof of Proposition~\ref{prop:rwy}]
Let $\bV_z=\operatorname{Cov}_p(\hat{\bmu})$.
The multinomial replicate weights give exactly
\begin{equation*}
    \widehat{\bV}_z=\operatorname{Cov}_*(\hat{\bmu}^*)
      =\sum_{s\in\mathcal S}
        \frac{(N_s/N)^2(1-f_s)}{n_s}\bS_{z,s},
\end{equation*}
where $\bS_{z,s}$ is the sample covariance matrix in stratum $s$,
computed with divisor $n_s-1$; census contributions are set to zero.
The moment assumptions imply
$E_p\|\hat{\bmu}-\bmu_0\|^4=O(n_0^{-2})$,
$E_*\|\hat{\bmu}^*-\hat{\bmu}\|^4=O_p(n_0^{-2})$, and
$\|\widehat{\bV}_z-\bV_z\|=o_p(n_0^{-1})$.
Taylor expansion gives
\begin{align*}
    F_N(\hat{\bmu})-F_N(\bmu_0)
       &=\ba_N^\T(\hat{\bmu}-\bmu_0)+\rho_N,
       &E_p\rho_N^2&=O(n_0^{-2}),\\
    F_N(\hat{\bmu}^*)-F_N(\hat{\bmu})
       &=\ba_N^\T(\hat{\bmu}^*-\hat{\bmu})+\rho_N^*,
       &E_*\rho_N^{*2}&=O_p(n_0^{-2}).
\end{align*}
For the second expansion, bounded second derivatives bound the
remainder by a constant times
$\|\hat{\bmu}-\bmu_0\|
 \|\hat{\bmu}^*-\hat{\bmu}\|
 +\|\hat{\bmu}^*-\hat{\bmu}\|^2$.
Cauchy--Schwarz, (V2), and (V3) now yield
$N^{-2}\Var_p(\hat t_m^{\mathrm{MAX}})=v_N^2\{1+o(1)\}$ and
$N^{-2}\Var_*(\hat t_m^*)=v_N^2\{1+o_p(1)\}$.
The conditional relative variance of the Monte Carlo sample variance is
$R_N^{-1}\{\kappa_N-(R_N-3)/(R_N-1)\}$,
which tends to zero under the stated condition.
\end{proof}

\section*{Acknowledgments}
This project has received funding from the Research Council of Lithuania (LMTLT), agreement No~S-MIP-25-10.

\setlength{\bibsep}{0pt}

\end{document}